\documentclass[a4paper,11pt]{article}
\usepackage{jinstpub} % for details on the use of the package, please see the JINST-author-manual
\usepackage{array}
\notoc

\title{\boldmath Flip-chip hybridisation at 25 µm-pitch using ENIG bumping and anisotropic conductive films}

\author[a,1]{Ahmet Lale,\note{Corresponding author}}
\author[b]{Giovanni Calderini,}
\author[a]{Dominik Dannheim,}
\author[a,d]{Moritz Lauser,}
\author[b]{Yahya Khwaira,}
\author[c]{Mateus Vicente Barreto Pinto,}
\author[b]{Bianca Raciti,}
\author[a]{Eushra Shaheen,}
\author[a]{Neil Wood.}

\affiliation[a]{CERN,\\Geneva, Switzerland}
\affiliation[b]{LPNHE-Paris, Centre National de la Recherche Scientifique,\\Paris, France}
\affiliation[c]{Université de Genève,\\Geneva, Switzerland}
\affiliation[d]{KIT - Karlsruhe Institute of Technology,\\Karlsruhe, Germany}

\emailAdd{ahmet.lale@cern.ch}

\abstract{Fine-pitch hybridisation processes are essential for next-generation pixel detectors and high-density microelectronic assemblies. Conventional bump-bonding techniques, although well established, are costly and challenging to implement for single-die applications, which are particularly relevant for research, development and prototyping involving multi-project wafers.

In this work, we present the further development of a flip-chip hybridisation process combining Electroless Nickel Immersion Gold (ENIG) bumping with Anisotropic Conductive Film (ACF) bonding. Both processes are compatible with single-die processing, providing a flexible approach for fine-pitch interconnections. The process is investigated using dedicated test chips fabricated on quartz substrates, featuring a 400 $\times$ 400 pixel matrix with a 25 \textmu m pitch. A 9 \textmu m-thick ACF is used, and the ENIG bump height is optimised using a custom geometrical calculation tool to match the ACF thickness. The electrical performance of the assemblies is assessed using integrated daisy-chain structures, allowing the interconnection yield to be evaluated through resistance measurements.

In addition, the radiation tolerance of the ENIG-ACF interconnections is investigated through proton irradiation campaigns performed at the CERN IRRAD facility. The electrical continuity of the daisy chains is characterised before and after irradiation to assess the stability of the interconnections under high-fluence conditions.}


\begin{document}
\maketitle
\addtocounter{page}{-1}
\flushbottom

\section{Introduction}
\label{sec:intro}

Pixel detectors with increasingly small pitches require interconnection techniques that maintain high electrical yield and mechanical reliability. Conventional bump-bonding techniques generally rely on wafer-level processing, making them costly and difficult to implement for single-die hybridisation, particularly for research and development and prototyping activities involving multi-project wafers (MPWs).

Alternative approaches compatible with single-die processing are being investigated within the CERN EP R\&D programme~\cite{cern-ep-rd} and the DRD3~\cite{drd3} collaborations. Anisotropic Conductive Films (ACFs) provide electrical connections through conductive particles embedded in a thin adhesive layer. In this work, ACF bonding is combined with Electroless Nickel Immersion Gold (ENIG) bumping~\cite{Ahmet1,Ahmet2,bangaru-inhouse,volker}. The in-house, maskless ENIG process enables metallic bumps to be created directly on the connection pads of individual ASIC and sensor dies. %The subsequent flip-chip bonding using ACF provides the electrical connection between the exposed bumps.

Previous work showed the feasibility of this approach on functional devices at 55 \textmu m pitch and investigated its extension to 25 \textmu m pitch using dedicated interconnect-test structures using 18 \textmu m thickness ACF ~\cite{Ahmet1,bangaru-inhouse,Ahmet2}. Further optimisation is required to improve the connection yield and assess the reliability of the process.

In this work, the ENIG-ACF process is further developed for 25 \textmu m-pitch interconnections using dedicated quartz test chips. A thinner, 9 \textmu m-thick ACF is investigated, together with optimised ENIG bump dimensions and bonding parameters. Proton irradiation tests were also performed at the CERN IRRAD facility to assess the radiation hardness of the interconnections.

%\section{25 \textmu m-Pitch test-chip bonding using ENIG bumping and ACF}

\section{Test structures and ENIG bumping}

\begin{figure}[htbp]
    \centering
    \begin{minipage}[t]{0.55\textwidth}
        \centering
        \includegraphics[width=\linewidth]{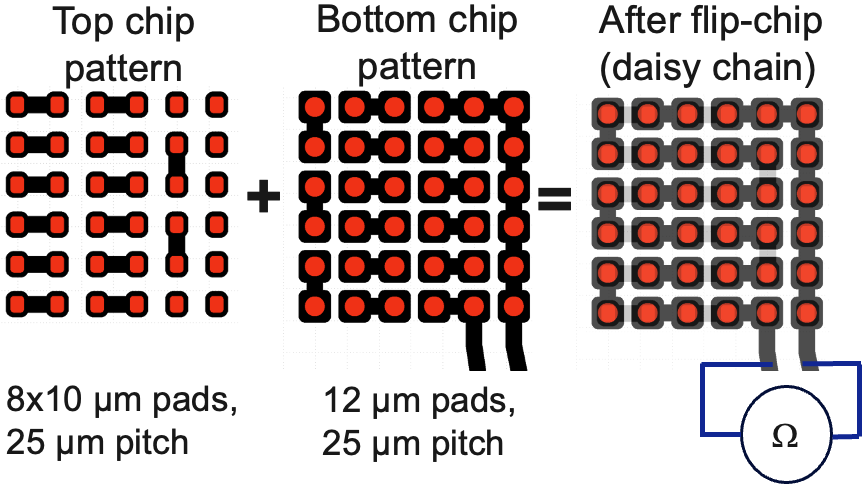}
        \caption{Schematic layout of the complementary top and bottom test chips, showing the electrical connections forming a daisy-chain structure.}
        \label{fig:daisy_chain_design}
    \end{minipage}\hfill
    \begin{minipage}[t]{0.4\textwidth}
        \centering
        \includegraphics[width=\linewidth]{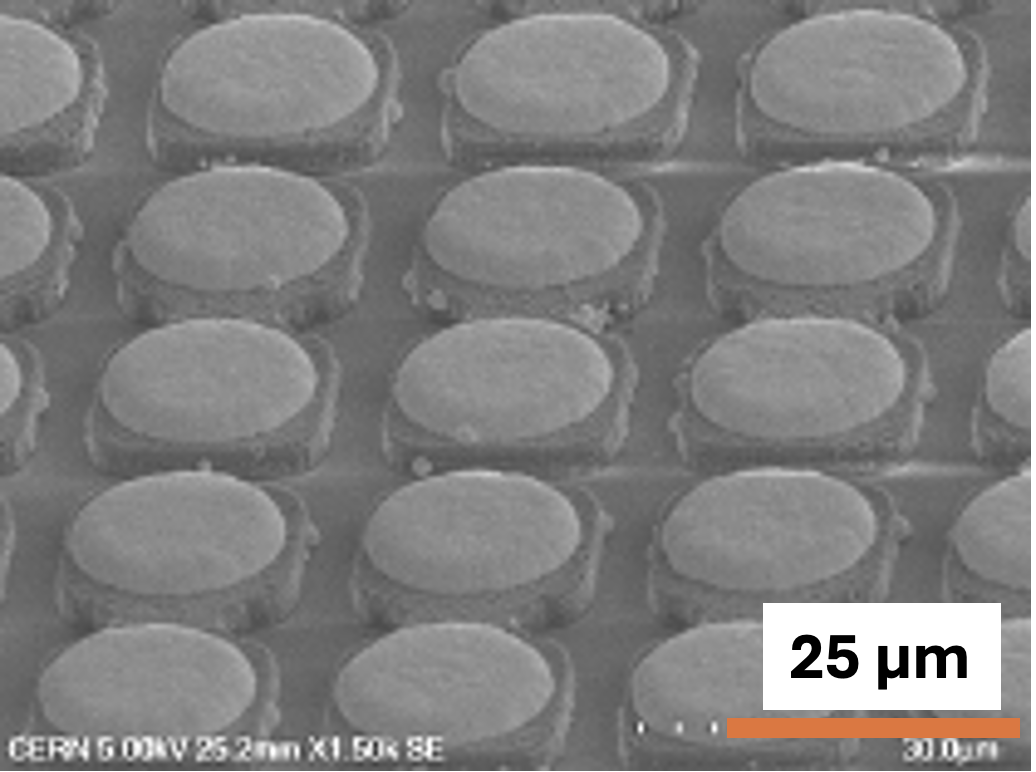}
        \caption{Tilted SEM image of the ENIG bumps deposited on the test-chip pads.}
        \label{fig:enig_bumps}
    \end{minipage}
\end{figure}

%Building on the ENIG-ACF hybridisation process previously presented~\cite{Ahmet1,Ahmet2,bangaru-inhouse}, further process development and optimisation were carried out to extend its applicability to finer-pitch interconnections. 
This work was performed using custom-designed interconnect-test chips fabricated on quartz substrates. The chips feature a 400 $\times$ 400 pixel matrix with a 25 \textmu m pitch~\cite{calderini-acf}, resulting in an
active pixel matrix of 10 $\times$ 10 mm$^2$. The top chip measures 11 $\times$ 11 mm$^2$ and features rectangular pad openings of 8 $\times$ 10 \textmu m$^2$, while the bottom chip measures 11 $\times$ 12 mm$^2$ and features circular pad openings with a diameter of 12 \textmu m. The transparent quartz substrate allows visual inspection of the alignment and conductive-particle distribution after ACF lamination. Daisy-chain structures are integrated into the test chips, with 48 daisy chains per assembly, each comprising 28 electrical connections in series. The continuity and resistance of each daisy chain can therefore be measured after flip-chip bonding to evaluate the interconnection yield. The complementary layouts of the two test chips and the resulting daisy-chain configuration are shown in Figure~\ref{fig:daisy_chain_design}.

Three assemblies were produced, each comprising two test chips. First, ENIG bumps were realised on the six chips using the in-house ENIG process~\cite{Ahmet1}. To ensure that the ACF volume can be accommodated between adjacent ENIG bumps, the bump height was optimised using a custom geometrical calculation tool~\cite{Ahmet2}. The tool takes into account the ACF thickness (9 \textmu m for this study), the pitch of the pixel matrix and the pad-opening diameter to determine the optimal bump geometry. For the parameters used in this study, the calculations indicated an optimal bump height of 4.2 \textmu m.

To obtain this bump height, the aluminium pads were pretreated with three zincation steps. Nickel deposition was then performed at 90 $^\circ$C, with a pH of 5 and a stabiliser concentration of 200 \textmu l/l, for 10 min. The immersion-gold deposition was carried out at 85 $^\circ$C for 5 min. The resulting median bump height was approximately 4.2 \textmu m, with standard deviations of 0.3 \textmu m. A tilted Scanning Electron Microscopy (SEM) image of the ENIG bumps is shown in Figure~\ref{fig:enig_bumps}.

Manufacturing defects in the test chips and the passivation layer led to several issues during the ENIG process. These included local missing ENIG bumps, short circuits between neighbouring pads, and cut access lines connecting the daisy chains. Such defects were observed in approximately 10\% of the daisy chains. This percentage refers to the proportion of daisy chains affected by at least one such defect and does not imply that the entire chain was defective. In some cases, the defect was limited to a single missing bump or a short circuit between two neighbouring bumps. The affected daisy chains were identified during the pre-bonding inspection, and the corresponding defects were therefore excluded from the subsequent calculation of the connection yield.

\section{Flip-chip bonding}
\begin{figure}[htbp]
    \centering
    \begin{minipage}[t]{0.31\textwidth}
        \centering
        \includegraphics[width=\linewidth]{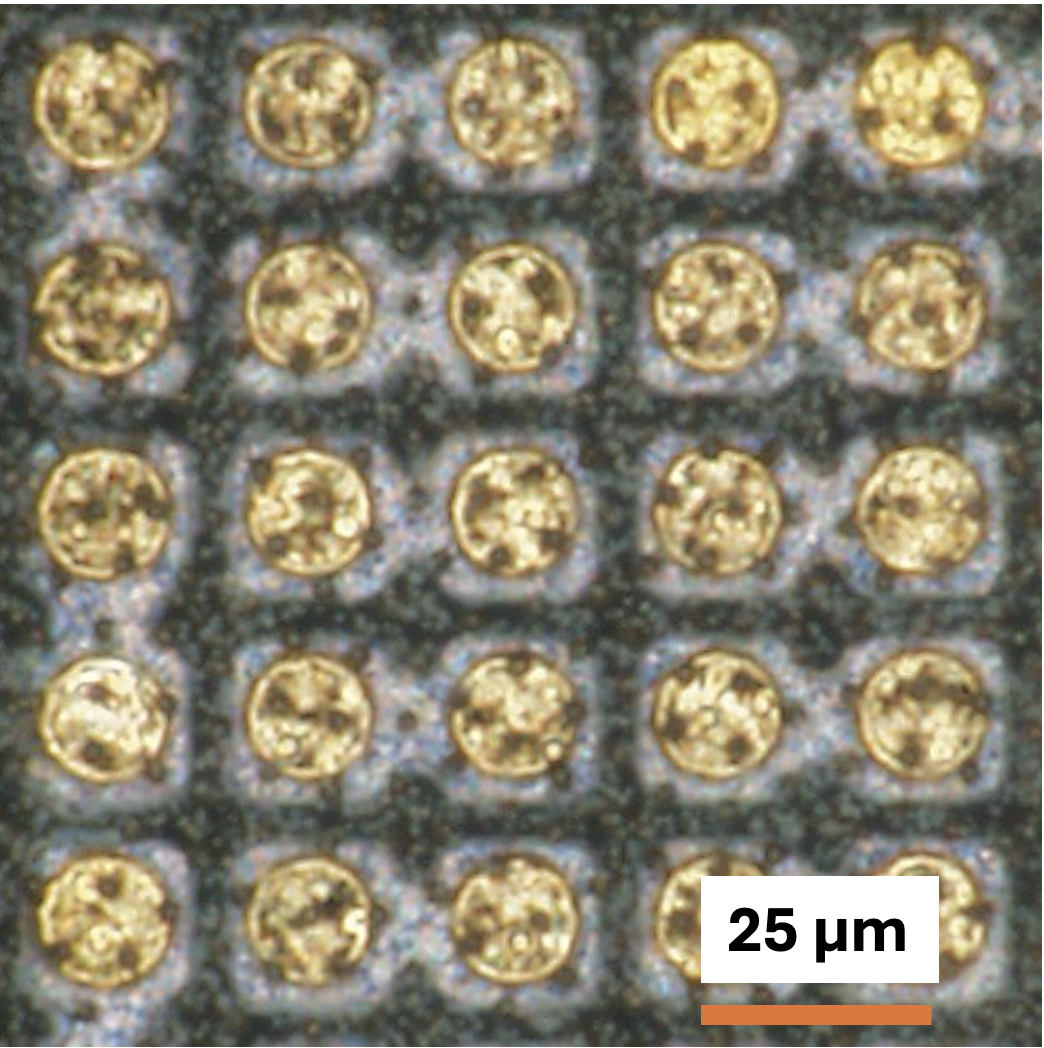}
        \caption{Optical microscope image of the test-chip surface after ACF lamination, showing conductive particles positioned on the ENIG bumps.}
        \label{fig:lamination}
    \end{minipage}\hfill
    \begin{minipage}[t]{0.31\textwidth}
        \centering
        \includegraphics[width=\linewidth]{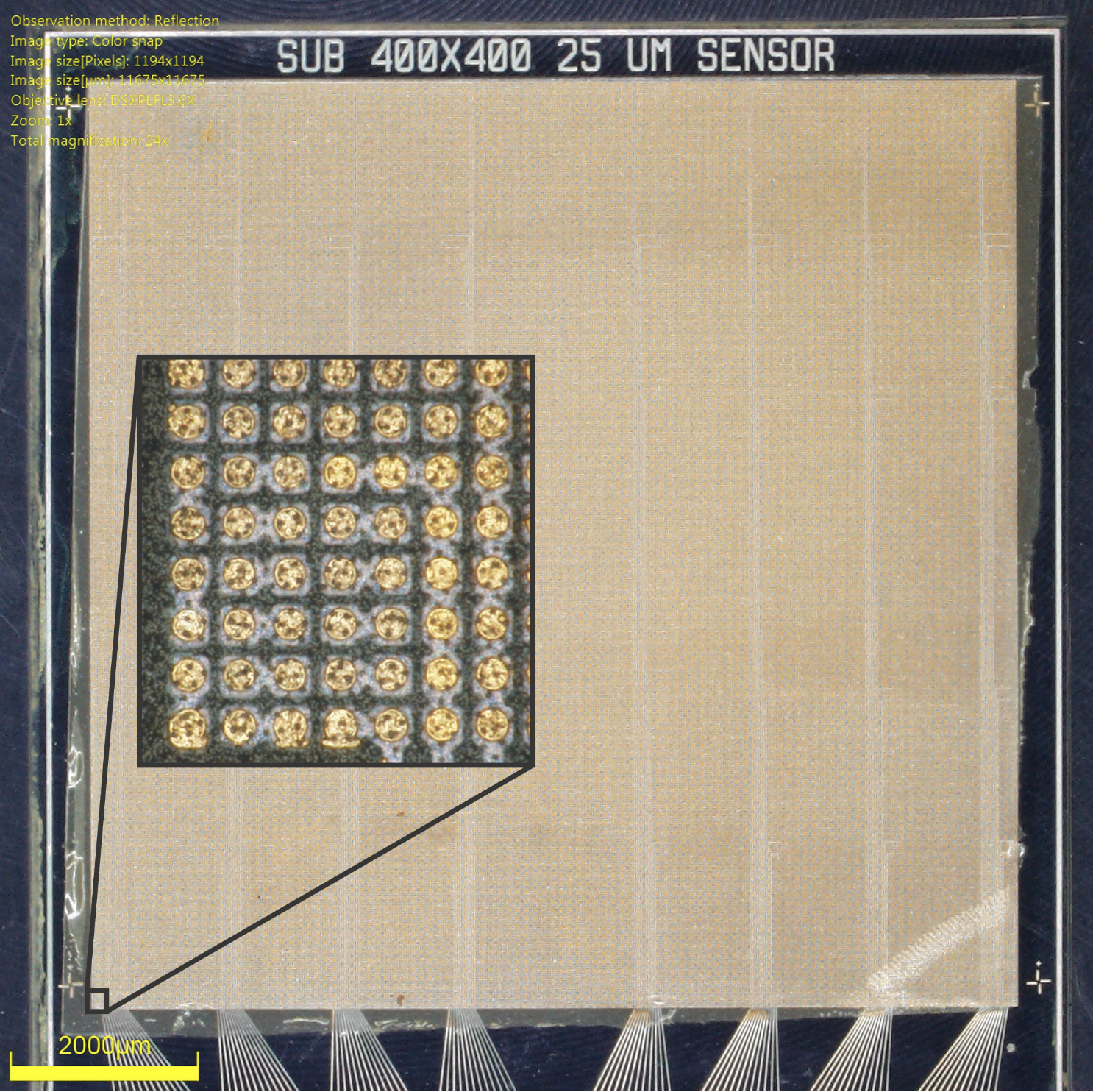}
        \caption{Optical microscope image after ACF lamination. The inset provides a magnified view of a daisy-chain region, showing conductive particles on the chip surface.}
        \label{fig:lamination_detail}
    \end{minipage}\hfill
    \begin{minipage}[t]{0.28\textwidth}
        \centering
        \includegraphics[width=\linewidth]{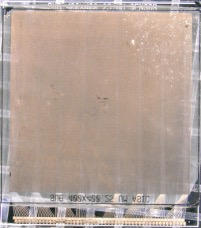}
        \caption{Image of a test-chip assembly after flip-chip bonding. The test chip is 11 mm wide.}
        \label{fig:assembly}
    \end{minipage}
\end{figure}

Prior to flip-chip bonding, the six chips were cleaned using argon plasma for 10 minutes. The ACF, consisting of an epoxy film containing gold-coated conductive particles with a diameter of 3.0 ± 0.25 µm and a density of 18,000 ± 1,000 particles/mm², was then cut to the size of the test structure and laminated onto one of the two chips using the flip-chip bonding machine. Lamination was performed at 80 °C under a force of 3.5 kgf for all three assemblies, in accordance with the ACF technical datasheet. Optical inspection after lamination showed an average of 3-4 conductive particles on each ENIG bump, as illustrated in Figure~\ref{fig:lamination} and~\ref{fig:lamination_detail}.

The flip-chip bonding parameters were varied between the assemblies. Assemblies A and B were bonded at 210 $^\circ$C under a force of 75 kgf, corresponding to the force calculated to achieve the 18 MPa pressure recommended in the ACF technical datasheet. For Assembly C, the bonding force was increased to 100 kgf, corresponding to a pressure close to the upper limit specified for the ACF. This higher force was investigated to assess whether increasing the bonding pressure could further improve the connection yield.

Although the post-bonding alignment accuracy of the equipment is specified as 0.5 \textmu m, a machine-calibration issue resulted in significantly larger alignment deviations, reaching up to 5 \textmu m, thereby reducing the overlap area between the opposing bumps and consequently the probability of trapping conductive particles between them. An image of a test-chip assembly after flip-chip bonding is shown in Figure~\ref{fig:assembly}.

% Figure 3 (ACF optical microscope image) is temporarily hidden.
\iffalse
\begin{figure}[htbp]
    \centering
    \includegraphics[width=0.3\textwidth]{figures/ACF}
    \caption{Optical microscope image of the anisotropic conductive film (ACF), showing the conductive particles embedded in the adhesive film.}
    \label{fig:acf}
\end{figure}
\fi

\section{Electrical characterisation}

To evaluate the connection yield, the electrical continuity of the daisy chains was evaluated using a probe station. Each assembly contains 48 daisy chains, with 28 individual connections in series in each chain. A chain is therefore considered electrically functional only when all 28 connections provide a continuous electrical path.
Reference measurements were performed separately to characterise the resistance of the access lines. These measurements were used to account for the access-line resistance and improve the reliability of the electrical characterisation. A daisy chain was considered functional only when electrical continuity through all 28 connections was confirmed and no short circuits between adjacent connections were detected.

%The resistance measured at the probe station includes contributions from the cables and probe needles, the contact between the needles and the contact pads, the access lines, and the daisy chain itself. The resistance contribution from the probe needles, cabling and needle contact was measured to be approximately 2 $\Omega$. The resistance of the access lines varies depending on the position of the daisy chain within the test structure. These parasitic contributions were therefore measured and subtracted from the raw resistance values to estimate the resistance of the daisy chains. A daisy chain was considered functional if its corrected resistance was between 5 and 1000 $\Omega$. Chains with a corrected resistance outside this range were considered non-functional.

The interconnection yield was estimated from a statistical analysis of the observed fraction of functional chains.
%, as described by Easterling~\cite{easterling-prairie}
Each daisy chain consists of 28 electrical connections in series and is therefore considered functional only when all 28 connections provide electrical continuity. Assuming that all connections have the same probability of being functional, $p$, and that their operation is statistically independent, the probability of a functional daisy chain is $p^{28}$. The individual connection yield can consequently be estimated from the proportion of functional daisy chains as:
\begin{equation}
p = \left(\frac{N_{\mathrm{functional\ chains}}}{N_{\mathrm{evaluated\ chains}}}\right)^{1/28}
\end{equation}
The applicability of this model is supported by the experimental characterisation of the interconnection structures. The ENIG bump heights showed a consistent distribution across the test chips, with a median value of 4.2 \textmu m and standard deviations of 0.3 \textmu m, without evidence of systematic plating defects. Furthermore, the conductive particles in the ACF are aligned and homogeneously distributed, providing comparable particle availability at the different interconnection sites. These observations support the assumption of a similar individual connection probability across the daisy chains. Chains presenting defects identified during the pre-bonding inspection were excluded from the yield calculation.

The resulting connection yields are presented in table~\ref{tab:yield}.

\begin{table}[htbp]
\centering
\caption{Measured daisy-chain functionality and calculated single-connection yield for the three assemblies.\label{tab:yield}}
\smallskip
\begin{tabular}{>{\centering\arraybackslash}p{1.5cm}
                >{\centering\arraybackslash}p{6cm}
                >{\centering\arraybackslash}p{5cm}}
\hline
Assembly ref. &
Functional daisy chains /
Number of evaluated daisy chains
on the assembly &
Calculated single-connection
yield\\
\hline
A & 26/40 & 98.5\%\\
B & 22/44 & 97.6\%\\
C & 31/45 & 98.7\%\\
\hline
\end{tabular}
\end{table}

%The average yield obtained for Assemblies A and B was 98.0\%, while Assembly C reached 98.7\%. The slightly higher yield observed for Assembly C suggests that increasing the bonding force may have a positive effect on the interconnection performance. However, the difference remains small and is not sufficient to establish a statistically significant improvement. Additional assemblies and systematic tests will therefore be required to confirm this trend and draw definitive conclusions.

The average estimated single-connection yield obtained for Assemblies A and B was 98.0\%, while Assembly C reached 98.7\%. Given the small difference between these values and the limited number of assemblies tested, no clear conclusion can be drawn regarding the influence of the bonding force on the interconnection yield.

%\subsection{Discussion}

The results show that the ENIG-ACF process can provide a high connection yield for 25 \textmu m-pitch test structures. The estimated single-connection yield is above 97\% for all three assemblies.

Compared with the previous study on chips with a similar pitch, which used an 18 \textmu m-thick ACF that was not optimised for fine-pitch applications~\cite{Ahmet2}, the ENIG-ACF hybridisation process was further improved using a new, thinner 9 \textmu m-thick ACF together with optimisation of the ENIG bump geometry. As a result, the connection yield was increased from approximately 90\% to close to 99\%.

%The estimated single-connection yields for Assemblies A and B, bonded at 75 kgf, were 98.5\% and 97.5\%, respectively, giving an average of 98.0\%. Assembly C, bonded at 100 kgf, reached 98.7\%. The slightly higher yield observed for Assembly C may indicate a positive effect of increasing the bonding force. However, the number of samples available is not sufficient to establish whether this difference is statistically significant. Further tests involving a larger number of samples are therefore required to confirm this trend and determine the influence of the bonding force on the connection yield.

The alignment measurements showed systematic offsets after bonding. The largest measured displacement was 5 \textmu m, corresponding to 20\% of the nominal 25 \textmu m pitch. Such an offset reduces the overlap between opposing ENIG bumps and consequently the area in which conductive particles can be trapped. Although a good overlap remained visible after bonding, these offsets may have contributed to some of the observed open connections. Higher interconnection yields are expected in future hybridisation runs following the calibration of the flip-chip machine.

%Further optimisation of the alignment and calibration of the flip-chip machine would therefore be beneficial.

%The results also highlight the importance of test-chip quality for the ENIG process. In particular, defects in the passivation layer can affect the quality of the ENIG deposition.

\section{Irradiation tests}

To assess the robustness of the ENIG-ACF hybridisation process under radiation conditions relevant for high-energy physics applications, proton irradiation tests were performed at the CERN IRRAD facility using a 24 GeV/c proton beam. The samples were irradiated to different fluences: sample A was irradiated up to 5.37 $\times 10^{15}$ n$_{\mathrm{eq}}$/cm$^2$, while samples B and C were irradiated up to 5.56 $\times 10^{15}$ n$_{\mathrm{eq}}$/cm$^2$. The irradiation resulted in estimated total ionising doses (TIDs) in silicon of approximately 2.8~MGy for sample A and 2.9~MGy for samples B and C~\cite{PDG2026}. Visual inspection after irradiation revealed no evidence of delamination. The electrical state of the daisy chains was evaluated before and after irradiation to assess the stability of the interconnections At the maximum fluence, no significant loss of electrical continuity was observed, with fewer than 0.3\% of initially functional connections becoming disconnected. These results demonstrate the good radiation stability of the ENIG-ACF interconnections up to a fluence of 5.56 $\times 10^{15}$ n$_{\mathrm{eq}}$/cm$^2$. For comparison, the innermost silicon tracking layers foreseen for the High-Luminosity LHC (HL-LHC) are designed to withstand fluences of the order of $10^{16}$ n$_{\mathrm{eq}}$/cm$^2$~\cite{uematsu-itk}. The maximum fluence applied to samples B and C in this study is therefore of the same order of magnitude as the radiation levels expected in highly irradiated regions of future LHC tracking detectors.

\section{Conclusion and outlook}

This work demonstrated the further improvement of the ENIG-ACF hybridisation process for fine-pitch interconnections down to 25 \textmu m. By using a thinner, 9 \textmu m-thick ACF and optimising the ENIG bump geometry and bonding parameters, the estimated single-connection yield reached about 98.0\%. These results represent a significant improvement over the approximately 90\% connectivity yield reported in the previous study~\cite{Ahmet2}, demonstrating the potential of the process for high-density, single-die hybridisation.

The electrical characterisation also highlighted the importance of the test-chip quality and process conditions. In particular, passivation-related defects affected a fraction of the daisy chains during ENIG processing and had to be excluded from the yield evaluation. 

The irradiation tests performed at the CERN IRRAD facility showed no measurable impact of irradiation on the connection yield after exposure to a total fluence of 5.56 $\times 10^{15}$ n$_{\mathrm{eq}}$/cm$^2$ (2.9~MGy). This provides an initial indication of the radiation hardness of the ENIG-ACF interconnections.

Further work will focus on two main aspects. First, the irradiation campaigns will be continued to expose the assemblies to higher fluences and investigate the radiation tolerance and limitations of the technique. Second, new test chips are currently being designed and will be fabricated to further investigate the ENIG-ACF hybridisation process. In addition, the flip-chip machine has now been calibrated, which is expected to improve alignment accuracy during future hybridisation runs and potentially lead to higher interconnection yields. Overall, the results confirm the potential of ENIG-ACF hybridisation as a flexible approach for fine-pitch single-die assembly, particularly in research and development and prototyping applications.

%Further work will focus on two main aspects. First, the irradiation campaigns will be continued to expose the assemblies to higher fluences and investigate the limits of the technique under radiation. Second, the alignment accuracy of the flip-chip bonding process will be improved to minimise positioning offsets and potentially increase the connection yield. Overall, the results confirm the potential of ENIG-ACF hybridisation as a flexible approach for fine-pitch single-die assembly, particularly in research and development and prototyping applications.

%\appendix
%\section{Some title}
%Please always give a title also for appendices.

\acknowledgments

The developments presented in this contribution are performed within the DRD3 collaboration on
Solid-State Detectors and in collaboration with the CERN EP R\&D programme on technologies for
future experiments. This project has received funding from the European Union’s Horizon 2020
Research and Innovation programme under GA no 101004761.

%\paragraph{Note added.} This is also a good position for notes added after the paper has been written.

% Bibliography

%% [A] Recommended: using JHEP.bst file
%% \bibliographystyle{JHEP}
%% \bibliography{biblio.bib}

%% or
%% [B] Manual formatting (see below)
%% (i) We suggest to always provide author, title and journal data or doi:
%% in short all the informations that clearly identify a document.
%% (ii) please avoid comments such as "For a review'', "For some examples",
%% "and references therein" or move them in the text. In general, please leave only references in the bibliography and move all
%% accessory text in footnotes.
%% (iii) Also, please have only one work for each \bibitem.

\end{document}